\pdfoutput=1
\documentclass[10pt,journal,twoside,final]{IEEEtran}
\usepackage{amsmath,amsfonts}
\usepackage{algorithmic}
\usepackage{algorithm}
\usepackage{array}
\usepackage[caption=false,font=footnotesize,labelfont=rm,textfont=rm]{subfig}
\usepackage{booktabs}
\usepackage{tabularx}
\usepackage{textcomp}
\usepackage{stfloats}
\usepackage{url}
\usepackage{verbatim}
\usepackage{graphicx}
\usepackage[percent]{overpic}
\usepackage{mathrsfs}
\usepackage{dsfont}
\usepackage{cite}
\usepackage{color}
\usepackage{multirow}

\newcommand{\std}[1]{{\scriptsize$\pm$#1}}

\begin{document}
\title{Data-Efficient RF Fingerprinting via Pre-Training on Ambient Over-the-Air Signals}

\author{Rui~Pan,
    Guanxiong~Shen,~\IEEEmembership{Member,~IEEE},
    Linning~Peng,~\IEEEmembership{Member,~IEEE},
    Guolin Yin,~\IEEEmembership{Member,~IEEE},
    Xinyu~Qi, and
    Liquan Chen,~\IEEEmembership{Member,~IEEE}
    
    \thanks{\textit{(Corresponding author: Guanxiong Shen.)}}
    \thanks{R.~Pan, G.~Shen, L.~Peng, and L.~Chen are with the School of Cyber Science and Engineering, Southeast University, Nanjing, China. (email: 230259649@seu.edu.cn; gxshen@seu.edu.cn; pengln@seu.edu.cn; lqchen@seu.edu.cn)}
    \thanks{X.~Qi is with the School of Communications and Information Engineering, Nanjing University of Posts and Telecommunications, Nanjing 210003, China, and also with the Jiangsu Key Laboratory of Intelligent Information Processing and Communication Technology, Nanjing University of Posts and Telecommunications, Nanjing 210003, China. (e-mail: xyqi@njupt.edu.cn)}
    \thanks{G.~Yin is with The Centre for
    Wireless Innovation (CWI), Queen’s University Belfast, Belfast, BT3 9DT,
    U.K. (email:G.Yin@qub.ac.uk)}

}

\maketitle

\begin{abstract}
Radio frequency fingerprint identification (RFFI) is a physical-layer authentication technique that distinguishes wireless transmitters by exploiting device-specific signal distortions caused by hardware imperfections in their analog front-ends.
Recent deep learning-based RFFI methods achieve strong identification performance by learning RF fingerprints directly from raw physical-layer signals.
However, training such models still requires large amounts of labeled signals actively collected from legitimate devices, which creates a major bottleneck for practical deployment.
This work shows that pervasive ambient over-the-air Wi-Fi transmissions can provide a freely available large-scale data source for unsupervised pre-training, thereby reducing reliance on actively collected labeled datasets.
Specifically, a contrastive learning framework trains a general RF encoder on these unlabeled ambient signals without device identity labels.
A domain-specific augmentation module, CIAug, emulates multipath propagation, residual carrier frequency offset, phase rotation, and noise during training to encourage channel-robust representations.
At deployment time, each legitimate device contributes only a few labeled enrollment packets.
A prototypical network, ProtoNet, fine-tunes the general encoder into a device-discriminative RF fingerprint encoder, whose per-device fingerprints support nearest-fingerprint identification at runtime.
Extensive experiments on a real-world prototype with commercial Wi-Fi dongles and a software-defined radio (SDR) receiver cover diverse indoor environments.
With only ten enrollment packets per device, the proposed framework achieves $96.74\%$ identification accuracy in the enrollment environment and $90.16\%$ on average across four unseen deployment environments.
\end{abstract}


\section{Introduction}

The rapid expansion of wireless connectivity has reshaped modern communication infrastructure, connecting consumer electronics, industrial devices, and Internet-of-Things deployments at an unprecedented scale.
This growth, however, also broadens the attack surface of wireless networks.
Adversaries can exploit the open wireless medium to conduct identity spoofing, unauthorized access, and replay attacks.
Conventional security mechanisms, such as cryptographic authentication and password-based access control, operate above the physical layer (PHY) and thus provide limited protection against attackers impersonating legitimate nodes at the signal level.
PHY security has thus emerged as a complementary approach that leverages inherent waveform properties to authenticate devices at the most fundamental level~\cite{xu2015device,zhang2025physical}.

Radio frequency fingerprint identification (RFFI) is a representative PHY-security technique that authenticates wireless transmitters based on hardware-induced signal signatures~\cite{brik2008wireless,wang2016wireless,zhang2021radio}.
It exploits subtle analog front-end imperfections introduced during manufacturing, such as I/Q imbalance, power amplifier non-linearity, and oscillator phase noise, which together produce a unique \textit{RF fingerprint} embedded in every transmitted waveform.
These hardware-induced distortions are imperceptible to normal communication, yet can be extracted as distinctive PHY-layer identifiers.
Deep learning has substantially advanced RFFI, with convolutional neural networks (CNNs), recurrent neural networks, and attention-based transformer models achieving strong identification accuracy across diverse wireless protocols including Wi-Fi, Zigbee, LoRa, and long-term evolution~\cite{merchant2018deep, al2020exposing, shen2021radio, al2021deeplora,yang2023led, shen2023toward, cai2024toward, yin2024multi,ardoin2025tracking,luo2025channel}.
By enabling end-to-end learning directly from raw PHY signals, deep learning removes the need for hand-crafted feature extraction and has become the prevailing approach in RFFI research~\cite{merchant2018deep,sankhe2019no,han2024data,yu2025frequency, zhang2025physical, shao2026receiver}.

Despite these advances, practical deployment of deep learning-based RFFI is constrained by the data-hungry nature of neural networks.
Training an effective classifier typically requires a large number of labeled packets from every legitimate device, making the construction of the training set itself a major burden.
Most existing pipelines address this requirement by collecting data in controlled environments or dedicated testbeds, where each transmitter can be forced to send enough packets and every packet can be labeled with a stable device identity~\cite{hanna2022wisig,sankhe2019oracle,roy2019rfal,shen2021radio,jian2021radio,xie2021generalizable,yin2024multi}.
Such procedures are difficult to sustain in real wireless systems, where transmitters are heterogeneous, often resource-constrained, and frequently join or leave the network.
Consequently, although deep learning drives state-of-the-art performance, the cost of collecting and maintaining large labeled RFFI training sets remains a major obstacle to practical deployment.

A natural way to relieve this data-hungry training requirement is to decouple representation learning from downstream tasks.
In modern artificial intelligence, pre-training followed by task-specific fine-tuning has become a standard strategy for reducing the amount of labeled data required by downstream tasks~\cite{chen2020simple,chen2021exploring,dehghani2023scaling}.
In computer vision, speech, and natural language processing, models routinely learn general representations from large-scale data sources and are then adapted to downstream tasks with far fewer labeled samples.
RFFI has a similar opportunity because ambient radio signals are already pervasive in virtually every modern environment.
Wi-Fi transmissions are especially abundant in urban spaces, where hundreds of frames are exchanged every second~\cite{freudiger2015talkative}.
Unlike image or speech datasets that must be explicitly collected, ambient Wi-Fi signals can be passively harvested as a large-scale RF pre-training data source without dedicated transmitters or manual labeling.
This observation raises a natural research question. \textbf{Can ambient over-the-air (OTA) Wi-Fi signals serve as a scalable and freely available source for RFFI pre-training?}
However, pre-training in wireless environments faces a critical challenge because ambient wireless signals do not provide reliable transmitter labels.
Commercial Wi-Fi devices increasingly randomize their MAC addresses, particularly during broadcast transmissions, to protect user privacy~\cite{vanhoef2016mac,he2022self}.
Packets from the same physical transmitter may therefore appear under different digital identities, and the decoded source address can no longer serve as trustworthy supervision.
Turning ambient OTA signals into an effective pre-training data source thus requires a dedicated unsupervised framework that can learn meaningful RF representations without ground-truth device labels~\cite{gong2020unsupervised,hao2023contrastive,liu2023overcoming,li2024self,shen2024federated,xiang2025sc3,pan2025residual, song2026green}.

An encoder trained on unlabeled ambient signals extracts general RF features, but these features are not yet organized around the specific transmitters to be authenticated.
A lightweight enrollment step with a few labeled packets per device turns them into device fingerprints.
This leads to a second research question. \textbf{How can a pre-trained general RF encoder be adapted into a device-discriminative RF fingerprint encoder using only a handful of labeled enrollment signals?}
Naively fine-tuning a parametric classifier with such limited data is prone to overfitting, particularly when enrollment is conducted under stable channel conditions that do not capture the full variability of the deployment environment~\cite{shen2024federated,li2024self}.
A robust few-shot enrollment mechanism is therefore needed to bridge the gap between general RF representation learning and device-discriminative RFFI task~\cite{yin2022fewsense,zhao2024cross,song2026green}.

Motivated by these challenges, we propose a data-efficient RFFI framework that uses ambient OTA Wi-Fi signals for RF pre-training and performs few-shot fingerprint enrollment with a prototypical network (ProtoNet)~\cite{snell2017prototypical}.
Although contrastive pre-training and ProtoNet are well established in computer vision, adapting them to RFFI is nontrivial. Subtle hardware impairments are much weaker than wireless channel and noise distortions, and naive signal perturbations leave the propagation channel shared across augmented views, causing the encoder to rely on channel characteristics rather than transmitter hardware. By addressing these domain-specific challenges, the proposed framework reduces the need for large labeled training sets while retaining accurate device identification under realistic wireless variations.
The main contributions are summarized as follows.

\begin{itemize}
    \item We show that pervasive ambient OTA Wi-Fi signals can serve as a freely available large-scale data source for RFFI pre-training, replacing active collection on dedicated testbeds with passive signal harvesting. To cope with unreliable device identities under MAC randomization, we develop an unsupervised contrastive learning framework that trains a general RF encoder on ambient signals for downstream RFFI.

    \item We develop a ProtoNet-based few-shot enrollment scheme that adapts the pre-trained RF encoder into a device-discriminative RF fingerprint encoder using only a handful of labeled signals per device. The adapted encoder computes compact fingerprints for legitimate devices, which are stored in a lightweight database for efficient distance-based identification at runtime.

    \item We introduce CIAug, a domain-specific augmentation module that emulates multipath propagation, residual carrier frequency offset, phase rotation, and noise in the time domain. During pre-training, it perturbs paired views with independent synthetic channels so that the encoder learns hardware impairments rather than shared channel characteristics. Extending this augmentation to enrollment further improves the robustness of the RFFI system to channel variations across deployment environments.

    \item We build a real-world RFFI prototype with COTS Wi-Fi dongles and a USRP B210 software-defined radio (SDR) receiver, and evaluate it across five representative indoor scenarios. With only ten enrollment packets per device, the proposed framework achieves $96.74\%$ accuracy in the enrollment environment and $90.16\%$ on average across four unseen environments.
\end{itemize}

Although this work focuses on Wi-Fi as a representative case study, the proposed methodology can be extended to other wireless technologies whose PHY signals can be passively captured from the ambient environment.

The remainder of this paper is organized as follows.
Section~\ref{sec:background} introduces the necessary background.
Section~\ref{sec:system_overview} presents the system overview.
Section~\ref{sec:pretraining} describes ambient OTA signal collection and RF pre-training.
Section~\ref{sec:downstream} details the few-shot enrollment and identification scheme.
Section~\ref{sec:experiment} reports the experimental evaluation.
Section~\ref{sec:related_works} reviews related work, and Section~\ref{sec:conclusion} concludes the paper.

\section{Preliminaries}\label{sec:background}

\subsection{Typical RFFI System and Limitations}\label{sec:rff_model}

\begin{figure}
    \includegraphics[width=1\linewidth]{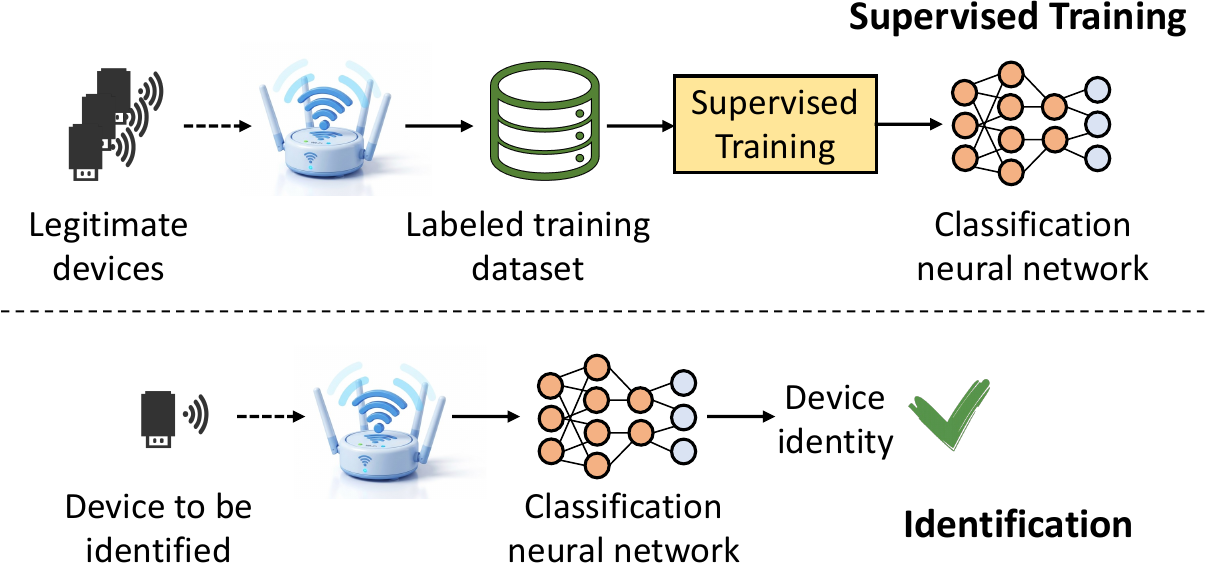}
    \caption{A typical supervised deep learning-based RFFI system. A classifier is trained on labeled signals from legitimate devices and is then used to identify the transmitter of incoming wireless packets.}
    \label{fig:typical_rffi}
\end{figure}
As illustrated in Fig.~\ref{fig:typical_rffi}, conventional deep learning-based RFFI systems typically follow a supervised training and identification pipeline.
During supervised training, the receiver collects wireless signals from a fixed set of $N_{\mathrm{tx}}$ legitimate transmitters and assigns each signal a device-identity label.
The resulting labeled training dataset is used to train a classification neural network.
During identification, a newly received PHY signal from a device to be identified is fed into the trained classifier, which predicts the transmitter identity.

Following common practice in Wi-Fi RFFI, RF fingerprints are extracted from the legacy preamble field~\cite{hanna2022wisig, xing2022design}.
Let $\mathbf{s}$ denote the ideal preamble, where $s[n]$ is the I/Q sample at time index $n$.
If the packet is transmitted by device $k$, the received baseband signal can be written as
\begin{equation}
    r_k[n]=h[n]*\mathcal{T}_k(s[n])+w[n],
    \label{eq:signal_model}
\end{equation}
where $*$ denotes the convolution operation, $h[n]$ is the channel impulse response (CIR), $\mathcal{T}_k(\cdot)$ is the transmitter-specific hardware distortion of device $k$, and $w[n]$ is additive noise.
Here, $\mathcal{T}_k(\cdot)$ carries the desired RF fingerprint, while the channel and noise terms introduce environmental variations.
From known transmitters, the receiver builds a labeled dataset
\begin{equation}
    \mathcal{D}_{\mathrm{train}}=\{(\mathbf{r}_m,c_m)\}_{m=1}^{M},
\end{equation}
where $\mathbf{r}_m$ is the $m$-th received preamble, $c_m\in\{1,\ldots,N_{\mathrm{tx}}\}$ is its transmitter label, and $M$ is the number of training samples. A classification network $g_{\Theta}(\cdot)$ is then trained by minimizing
\begin{equation}
    \Theta^*=\operatorname*{argmin}_{\Theta}\sum_{(\mathbf{r},c)\in\mathcal{D}_{\mathrm{train}}}\mathcal{L}(g_{\Theta}(\mathbf{r}),c),
\end{equation}
where $\mathcal{L}(\cdot,\cdot)$ is often the cross-entropy loss. During inference, the predicted transmitter identity is obtained by feeding a newly received signal into $g_{\Theta^*}(\cdot)$.

Although this pipeline is effective in controlled settings, it relies on assumptions that rarely hold in practice.
\begin{itemize}
    \item The labeled training dataset must be actively collected from all legitimate devices, which becomes expensive as the number of devices grows. Moreover, when the dataset is collected under fixed channel conditions, the trained classifier may learn environment-dependent patterns and generalize poorly to new locations or channel states.
    \item The classifier is tied to the device identities observed during training. When a new device joins the network, the system must collect new labeled enrollment packets and update the network, which is impractical for resource-constrained or frequently changing deployments.
\end{itemize}
These constraints motivate our approach, which learns a general RF representation from ambient OTA signals through unsupervised pre-training, and then enrolls each device with only a small number of labeled packets.

\subsection{MAC Address Randomization}\label{sec:mac_randomization}
\begin{figure}[!t]
    \includegraphics[width=1\linewidth]{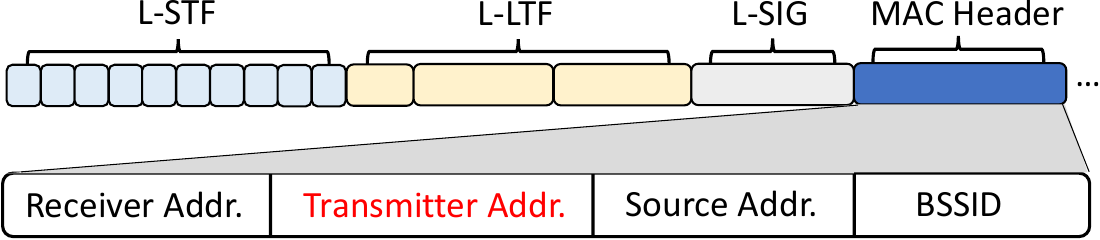}
    \caption{Wi-Fi packet structure highlighting the transmitter address field in the MAC header, which is commonly randomized to protect user privacy.}

    \label{fig:mac_randomization}
\end{figure}

As illustrated in Fig.~\ref{fig:mac_randomization}, each Wi-Fi frame carries the transmitter address in the MAC header. This MAC address is typically a globally unique hardware identifier assigned to the wireless interface during manufacturing. Although it facilitates device identification, it also enables persistent user tracking and raises serious privacy concerns~\cite{freudiger2015talkative, vanhoef2016mac}. To reduce this risk, modern Wi-Fi devices increasingly adopt MAC address randomization, which replaces the hardware identifier with time-varying locally administered addresses. Consequently, packets from the same physical transmitter may appear under different MAC identities, and the decoded MAC address no longer serves as a reliable device label~\cite{he2022self,shen2024federated}.

This behavior directly affects RFFI training signal collection.
A standard Wi-Fi receiver can decode the MAC header and recover the transmitter address, but randomized identifiers cannot serve as reliable supervision labels for RFFI pre-training.
Wi-Fi packets from one physical transmitter may correspond to multiple temporary identities, introducing severe label noise that would corrupt any supervised training objective.
The ambient OTA dataset used in this work must therefore be treated as fully unlabeled, which motivates the unsupervised learning formulation in the following sections.

\section{System Overview}\label{sec:system_overview}

\begin{figure*}[!t]
    \centering
    \includegraphics[width=0.9\linewidth]{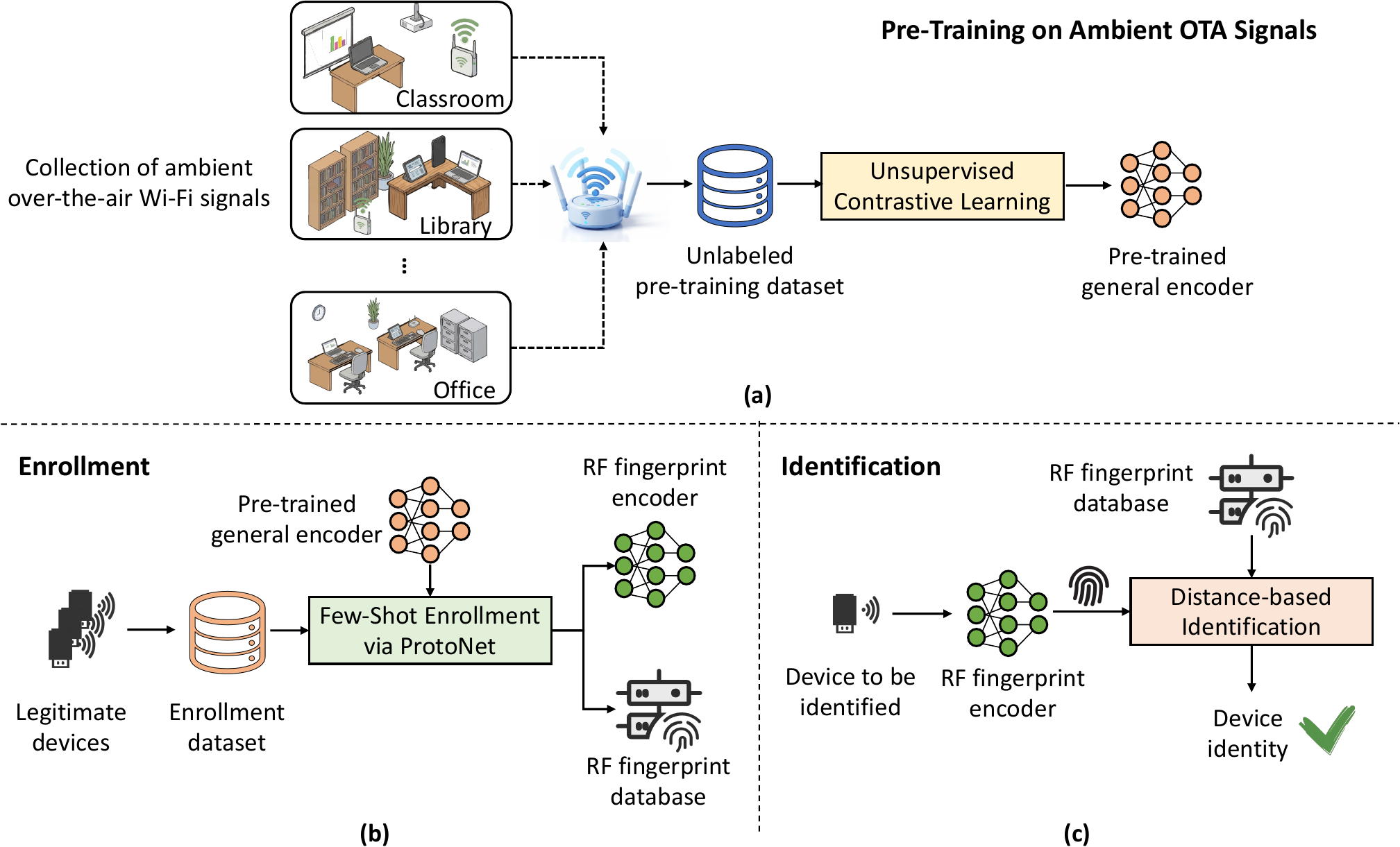}
    \caption{Proposed RFFI framework. (a) Pre-Training on Ambient Over-the-Air Signals. (b) Few-Shot Enrollment via ProtoNet. (c) Distance-Based Identification.}
    \label{fig:system_overview}
\end{figure*}

The proposed RFFI framework is illustrated in Fig.~\ref{fig:system_overview}.
It follows a three-stage pipeline comprising pre-training on unlabeled ambient OTA signals, few-shot enrollment of legitimate devices, and distance-based online identification.
The key idea is to shift the bulk of representation learning to the ambient pre-training stage, so that deployment requires only a few labeled packets from each legitimate device.

\begin{itemize}
    \item \textbf{Stage I Pre-Training on Ambient Over-the-Air Signals.}
    This stage, detailed in Section~\ref{sec:pretraining}, exploits freely available ambient Wi-Fi signals to learn a general RF representation without requiring any device identity labels.
    The receiver passively captures ambient Wi-Fi transmissions to build a large-scale unlabeled dataset.
    A general RF encoder is then trained on these signals via contrastive learning, augmented by a CIAug module that emulates channel and synchronization perturbations to encourage channel-robust RF representations.
    The output of this stage is a general RF encoder that maps a raw Wi-Fi PHY signal into a compact feature vector.

    \item \textbf{Stage II Few-Shot Enrollment via ProtoNet.}
    This stage, detailed in Section~\ref{sec:downstream}, adapts the general RF encoder into a deployment-specific RF fingerprint encoder and registers the fingerprints of legitimate devices.
    Each device transmits a small number of labeled enrollment packets, which are used to fine-tune the pre-trained encoder with prototypical loss.
    Rather than training a classifier from scratch in the few-shot setting, this procedure calibrates the general RF feature space into a device-discriminative RF fingerprint space.
    After fine-tuning, the RF fingerprints of the enrolled devices are extracted from the enrollment packets and stored in a database.
    The output of this stage is a fine-tuned RF fingerprint encoder together with a registered fingerprint database.

    \item \textbf{Stage III Distance-Based Identification.}
    During online operation, detailed in Section~\ref{sec:downstream}, the receiver extracts the feature of each incoming packet and matches it against the registered fingerprints to identify the transmitter.
\end{itemize}

\section{Pre-Training on Ambient Over-the-Air Signals}\label{sec:pretraining}

\subsection{Ambient Wi-Fi Signal Collection}\label{sec:signal_mining}

The core idea of the pre-training stage is to exploit the abundance of ambient Wi-Fi signals as a freely available data source for learning a general RF encoder, which can then be adapted to downstream RF fingerprinting tasks with minimal labeled data.
In modern urban environments, a wide variety of devices continuously broadcast probe requests, beacons, and data packets over the air.
We passively harvest these OTA transmissions to build a large-scale unlabeled dataset, eliminating the need for a purpose-built testbed.

To collect raw PHY signals, we implement a Wi-Fi receiver using an SDR running a GNU Radio program as detailed in Section~\ref{sec:experiment}.
The receiver performs Wi-Fi baseband demodulation and verifies packet integrity via parity check and cyclic redundancy check. Wi-Fi packets that fail decoding are discarded to ensure signal quality, and the coarse carrier frequency offset of each retained packet is estimated from the preamble and compensated.
We retain only the legacy preamble field of decoded packets, which consists of the 160-sample L-STF and the 160-sample L-LTF at a 20\,MHz sampling rate.\footnote{Following common practice in RFFI, we use only the legacy preamble so that the learned features are independent of payload content.} The pre-training dataset is thus defined as
\begin{equation}
    \mathcal{D} = \{ \mathbf{r}_i \in \mathbb{C}^{320} \}_{i=1}^{M},
\end{equation}
where each $\mathbf{r}_i$ is an unlabeled 320-sample complex-valued I/Q vector and $M$ is the number of collected packets.
To maximize transmitter and environment diversity, signals are collected across office buildings, lecture rooms, and public libraries.

\subsection{Unsupervised Contrastive Learning}\label{sec:unsupervised_contrastive_learning}

\begin{figure}[!t]
    \centering
    \begin{overpic}[width=\linewidth]{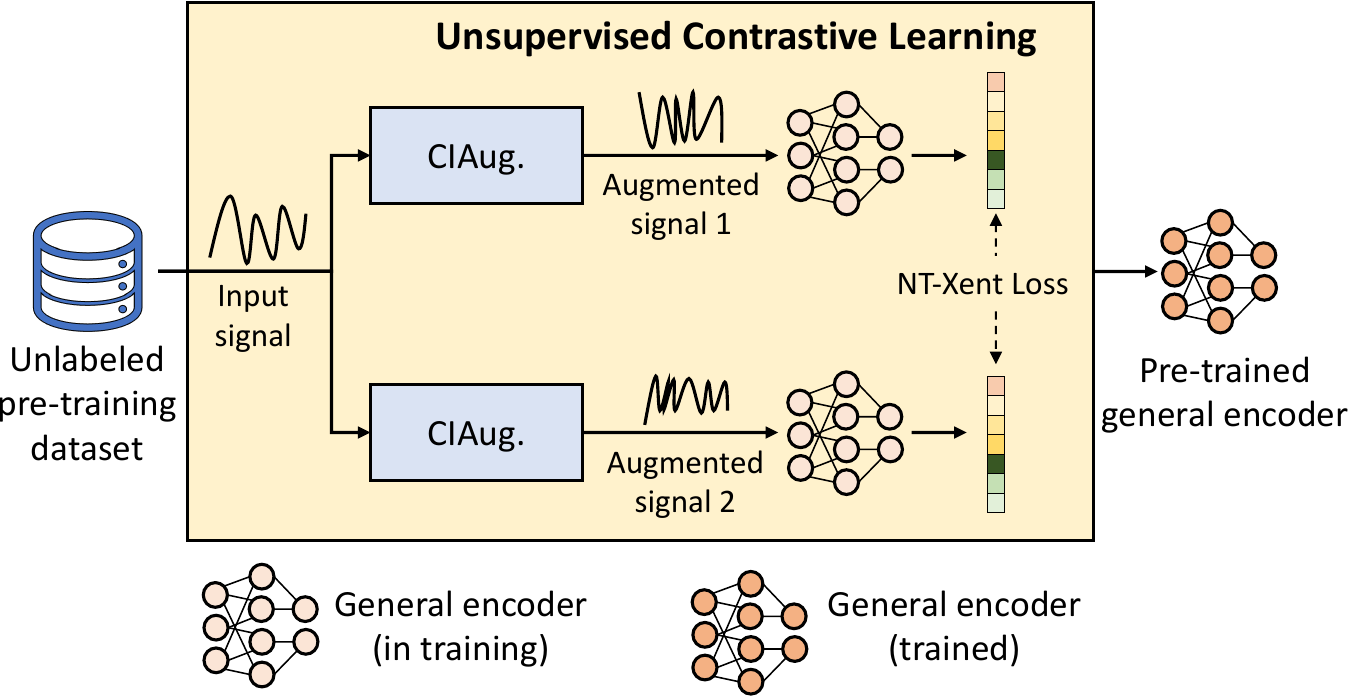}
    \end{overpic}
    \caption{Unsupervised contrastive learning framework. For each preamble, CIAug generates two augmented views, and the NT-Xent loss encourages the encoder to produce similar representations for views of the same preamble.}
    \label{fig:unsupervised_contrastive}
\end{figure}

Using the unlabeled dataset $\mathcal{D}$, we pre-train the RF encoder via a contrastive learning pipeline that requires no ground-truth device identity labels.
As illustrated in Fig.~\ref{fig:unsupervised_contrastive}, for each preamble sampled from $\mathcal{D}$, CIAug independently generates two augmented signals that simulate diverse channel and impairment conditions.
The encoder maps both augmented signals into a feature space, where the NT-Xent loss encourages invariance to channel effects and synchronization errors while preserving transmitter-specific RF features.

\subsubsection{Channel and Impairment Augmentation}

We design a wireless-specific augmentation pipeline, CIAug, that operates in the time domain and passes each received preamble through a cascade of modules simulating realistic channel effects and hardware impairments.
During each training iteration, the pipeline sequentially applies a synthetic multipath channel, residual carrier frequency offset (CFO), random phase rotation, and additive white Gaussian noise (AWGN).
The resulting output constitutes one augmented signal, and a second augmented signal is independently generated by applying the same pipeline with different random draws.

Let $\mathbf{r}^{(0)} = \mathbf{r}$ denote the input preamble, and let $\mathbf{r}^{(m)}$ denote the intermediate signal after the $m$-th module. The final augmented output is $\mathbf{r}' = \mathbf{r}^{(4)}$.

\paragraph{Synthetic Multipath Channel}
Training exclusively on OTA signals may cause the encoder to learn propagation-dependent patterns tied to the specific collection environment. To reduce this environment-specific dependence, we convolve each input with a synthetic CIR randomly sampled from the standard WLAN TGn channel models B through F~\cite{wlanTGnChannel} and further apply a random time delay as
\begin{equation}
    \mathbf{r}^{(1)} = \mathbf{r}^{(0)} * \mathbf{h}_{\mathrm{aug}},
\end{equation}
where $\mathbf{h}_{\mathrm{aug}}$ denotes the randomly sampled augmentation CIR. By exposing the encoder to diverse synthetic propagation conditions during training, it is encouraged to learn channel-robust features that generalize beyond the specific environments in which the ambient signals were collected.

\paragraph{Residual CFO}
In addition to multipath distortion, practical receivers exhibit residual CFO even after standard compensation, due to estimation errors and oscillator drift. To make the encoder invariant to residual CFO, we apply a synthetic random frequency shift $\Delta f_r$ to the signal as
\begin{equation}
    r^{(2)}[n] = r^{(1)}[n] \cdot e^{j 2\pi \Delta f_r n/f_s},
\end{equation}
where $\Delta f_r \sim \mathcal{U}[-500, 500]$\,Hz, $\mathcal{U}[a,b]$ is the uniform distribution over $[a,b]$, and $f_s$ is the sampling rate. This augmentation masks the actual residual CFO and encourages the encoder to learn features invariant to imperfect frequency estimation.

\paragraph{Random Phase Rotation}
Radio wave propagation introduces a random phase rotation at the receiver, and hardware impairments such as oscillator phase noise further contribute unpredictable phase offsets. To make the encoder invariant to absolute phase variations from both sources, we apply a random phase rotation given by
\begin{equation}
    r^{(3)}[n] = r^{(2)}[n] \cdot e^{j\varphi}, \quad \varphi \sim \mathcal{U}[-\pi, \pi].
\end{equation}

\paragraph{Gaussian Noise}
To improve robustness under varying signal-to-noise ratios (SNRs), we inject AWGN as
\begin{equation}
    r^{(4)}[n] = r^{(3)}[n] + w[n],
\end{equation}
where the per-sample SNR is drawn from $\mathcal{U}[0, 30]$\,dB during training.
Exposing the encoder to a wide SNR range during training substantially improves its generalization under low-SNR deployment conditions.

\subsubsection{Encoder Architecture}

\begin{table}[!t]
    \centering
    \caption{Architecture of the Proposed Encoder $f_{\theta}(\cdot)$}
    \label{tab:encoder_stages}
    \footnotesize
    \setlength{\tabcolsep}{5pt}
    \renewcommand{\arraystretch}{1.15}
    \begin{tabular*}{\linewidth}{@{\extracolsep{\fill}}lllll@{}}
        \toprule
        \textbf{Stage} & \textbf{Component} & \textbf{Channels} & \textbf{Kernel / Stride} & \textbf{Output} \\
        \midrule
        Input & Preamble & -- & -- & $\mathbf{r} \in \mathbb{C}^{320}$ \\
        Preprocess & FFT + Re/Im & 2 & -- & $\mathbf{x} \in \mathbb{R}^{2 \times 320}$ \\
        \midrule
        \multirow{3}{*}{Block 1}
        & Conv1D & 64 & 7 / 1 & $64 \times 314$ \\
        & Conv1D & 64 & 5 / 1 & $64 \times 310$ \\
        & MaxPool1D & 64 & 2 / 2 & $64 \times 155$ \\
        \midrule
        \multirow{3}{*}{Block 2}
        & Conv1D & 128 & 7 / 1 & $128 \times 149$ \\
        & Conv1D & 128 & 5 / 1 & $128 \times 145$ \\
        & MaxPool1D & 128 & 2 / 2 & $128 \times 72$ \\
        \midrule
        \multirow{3}{*}{Block 3}
        & Conv1D & 256 & 7 / 1 & $256 \times 66$ \\
        & Conv1D & 256 & 5 / 1 & $256 \times 62$ \\
        & MaxPool1D & 256 & 2 / 2 & $256 \times 31$ \\
        \midrule
        Head & GAP + Flatten & -- & -- & $\mathbf{z} \in \mathbb{R}^{256}$ \\
        \bottomrule
    \end{tabular*}
\end{table}

The encoder architecture is summarized in Table~\ref{tab:encoder_stages}.
Following time-domain augmentation, each signal is power-normalized and transformed to the frequency domain via the fast Fourier transform (FFT) as
\begin{equation}
    \mathbf{R} = \mathcal{F}(\mathbf{r}'),
\end{equation}
where $\mathbf{R} \in \mathbb{C}^{320}$ is the resulting complex spectrum. Since the CNN operates on real-valued inputs, we decompose $\mathbf{R}$ into its real and imaginary components and stack them along the channel dimension to form
\begin{equation}
    \mathbf{x} = \begin{bmatrix} \Re(\mathbf{R}),\ \Im(\mathbf{R}) \end{bmatrix} \in \mathbb{R}^{2 \times 320}.
\end{equation}

The encoder $f_\theta(\cdot)$ processes $\mathbf{x}$ through three hierarchical 1D convolutional blocks followed by a global average pooling (GAP) head. Every convolutional layer is followed by batch normalization and ReLU activation, and each block concludes with max pooling to progressively condense spectral features before the GAP layer aggregates the final feature maps into a 256-dimensional feature vector given by
\begin{equation}
    \mathbf{z} = f_\theta(\mathbf{x}) \in \mathbb{R}^{256}.
\end{equation}

\subsubsection{Contrastive Learning Loss}\label{sec:contrastive_loss}

Building on CIAug and the encoder described above, we train the encoder with an unsupervised contrastive objective adapted from SimCLR~\cite{chen2020simple}.
Following the instance-discrimination paradigm from unsupervised visual representation learning~\cite{wu2018unsupervised,he2020momentum}, this objective treats each unlabeled packet as a distinct instance without requiring transmitter labels.
For each received signal $\mathbf{r}_i \in \mathcal{D}$, CIAug generates two independently augmented signals, and the encoder maps each to a feature vector.
The two feature vectors derived from the same preamble form a positive pair, while all other feature vectors in the same mini-batch serve as negatives.

For a mini-batch of $B$ received signals, CIAug produces $2B$ augmented signals, and the encoder maps them to feature vectors $\{\mathbf{z}_k\}_{k=1}^{2B}$. Following SimCLR, a two-layer projection head $g_{\phi}(\cdot)$ maps each feature vector to a $128$-dimensional embedding $\mathbf{u}_k = g_{\phi}(\mathbf{z}_k)$ on which the loss is computed, and the head is discarded after pre-training. For an anchor $i$, let $j(i)$ denote its positive counterpart derived from the same preamble. The NT-Xent loss for this pair is
\begin{equation}
    \mathcal{L}_{i,j(i)} = -\log\frac{e^{\mathrm{sim}(\mathbf{u}_i, \mathbf{u}_{j(i)})/\tau}}{\sum_{k=1}^{2B} \mathds{1}_{[k \neq i]}\, e^{\mathrm{sim}(\mathbf{u}_i, \mathbf{u}_k)/\tau}},
    \label{eq:nt_xent}
\end{equation}
where $\tau$ is the temperature controlling the concentration of the similarity distribution, and $\mathrm{sim}(\cdot,\cdot)$ is the cosine similarity
\begin{equation}
    \mathrm{sim}(\mathbf{u}_i, \mathbf{u}_j) = \frac{\mathbf{u}_i^{\top} \mathbf{u}_j}{\|\mathbf{u}_i\|_2 \cdot \|\mathbf{u}_j\|_2}.
    \label{eq:similarity}
\end{equation}
The overall mini-batch objective is
\begin{equation}
    \mathcal{L}_{\mathrm{cl}}(\mathcal{B};\theta)=\frac{1}{2B}\sum_{i=1}^{2B}\mathcal{L}_{i,j(i)},
\end{equation}
where $\mathcal{B}\subset\mathcal{D}$ is a mini-batch. The pre-training objective is
\begin{equation}
    \theta^* = \operatorname*{argmin}_{\theta} \sum_{\mathcal{B}\subset\mathcal{D}} \mathcal{L}_{\mathrm{cl}}(\mathcal{B};\theta).
\end{equation}

Although other packets from the same transmitter appear as negative pairs in the NT-Xent loss~\eqref{eq:nt_xent}, this instance-discrimination objective still groups same-device signals together.
In contrastive learning, aligning positive pairs enforces invariance to the applied augmentations, while dispersing negative pairs on the hypersphere prevents feature collapse~\cite{wu2018unsupervised,wang2020understanding,wang2021understanding,tian2020makes}.
In Wi-Fi RFFI, all transmitters emit the same standardized L-STF and L-LTF waveform.
Consequently, the two CIAug-augmented views of a preamble share identical transmitter hardware impairments, whereas their multipath, CFO, phase, and noise realizations are independently randomized.
Pulling these two views together forces the encoder to suppress channel and noise variations and retain only stable hardware impairments.
Because different packets from the same transmitter differ mainly in these suppressed factors while carrying the same hardware characteristics, the encoder naturally maps them to nearby features even when they appear as negative pairs.

\section{Few-Shot Enrollment and Identification}\label{sec:downstream}
\begin{figure}[!t]
    \centering
    \includegraphics[width=1\linewidth]{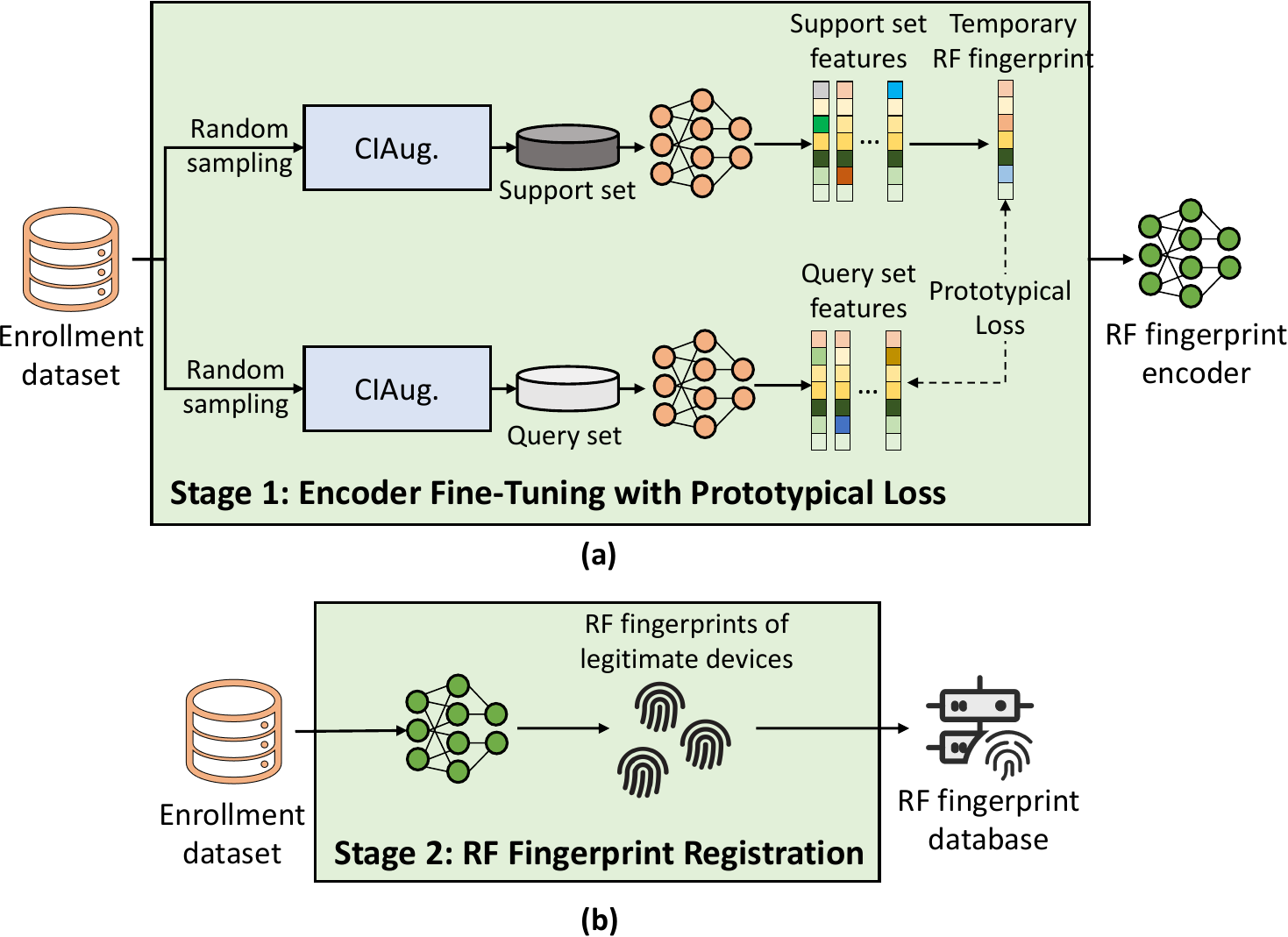}
    \caption{ProtoNet-based few-shot enrollment and identification. (a) Stage~1 encoder fine-tuning, where the pre-trained encoder is optimized via prototypical loss on CIAug-augmented support and query sets constructed from the enrollment packets. (b) Stage~2 RF fingerprint registration, where the RF fingerprints $\boldsymbol{\mu}_c^*$ are recomputed from the clean enrollment signals using the fine-tuned encoder and stored for online identification.}
    \label{fig:enrollment}
\end{figure}

After unsupervised pre-training, the encoder $f_\theta$ maps each received signal into a general RF feature space that captures characteristics robust to channel and synchronization distortions.
Since this feature space is learned without device-identity labels, it is not yet directly suitable as an RF fingerprint space for the devices to be enrolled.
The downstream stage bridges this gap by using only a few labeled enrollment packets per device to calibrate the general feature space into a device-discriminative RF fingerprint space.
It then registers the fingerprint of each enrolled device and performs identification through distance-based comparison, as shown in Fig.~\ref{fig:enrollment}.

\subsection{Few-Shot Enrollment via ProtoNet}

Suppose $C$ legitimate devices are to be enrolled in the RFFI system. During enrollment, each device transmits $K$ labeled packets, forming the enrollment set
\begin{equation}
    \mathcal{E} = \{(\mathbf{r}_{c,k}, c)\}_{c=1,\,k=1}^{C,\,K}.
\end{equation}
Enrollment proceeds in two stages.
Stage~1 fine-tunes the pre-trained encoder with prototypical loss on $\mathcal{E}$, and Stage~2 uses the fine-tuned encoder to register the device RF fingerprints.

\subsubsection{Stage 1 Encoder Fine-Tuning with Prototypical Loss}

As illustrated in Fig.~\ref{fig:enrollment}(a), Stage~1 fine-tunes the pre-trained encoder through episodic optimization.
Since the enrollment set $\mathcal{E}$ contains only a few samples, training a parametric classifier from scratch can be unstable and prone to overfitting.
We therefore adopt ProtoNet~\cite{snell2017prototypical}, a metric-based few-shot learning algorithm that replaces the parametric classifier with prototype-based distance comparison and requires only a few labeled samples per class.
In each episode, a support set is used to construct class-level prototypes, while a query set evaluates how well these prototypes separate different devices.
Because $\mathcal{E}$ is small, the CIAug module from Section~\ref{sec:unsupervised_contrastive_learning} is applied on the fly to the enrollment packets, generating diverse augmented signals without collecting additional labeled data.

Each fine-tuning episode is thus constructed from $\mathcal{E}$ with on-the-fly CIAug augmentation, and all $C$ enrolled devices are included in every episode. The support set is defined as
\begin{equation}
    \mathcal{S} = \{(\mathbf{r}'_{c,k}, c)\}_{c=1,\,k=1}^{C,\,K},
\end{equation}
where $\mathbf{r}'_{c,k}$ is an independently augmented view of the enrollment packet $\mathbf{r}_{c,k}$. Thus, $\mathcal{S}$ has the same size as $\mathcal{E}$, namely $C K$ samples. The query set is defined as
\begin{equation}
    \mathcal{Q} = \{(\tilde{\mathbf{r}}_{c,t}, c)\}_{c=1,\,t=1}^{C,\,Q},
\end{equation}
where $\tilde{\mathbf{r}}_{c,t}$ is generated by sampling an enrollment packet from device $c$ and applying CIAug independently. The query set contains $C Q$ samples in total.

Let $\mathbf{z}_{c,k} \in \mathbb{R}^{256}$ denote the feature vector extracted by $f_{\theta}$ from the $k$-th augmented support signal of device $c$. The prototype of device $c$ is computed from the support set as\footnote{The prototypes registered in Stage~2 serve as the device RF fingerprints.}
\begin{equation}
    \boldsymbol{\mu}_c = \frac{1}{K} \sum_{k=1}^{K} \mathbf{z}_{c,k}.
    \label{eq:prototype}
\end{equation}
These prototypes serve as temporary device representatives during fine-tuning. For the $t$-th augmented query signal from device $c$, let $\tilde{\mathbf{z}}_{c,t} \in \mathbb{R}^{256}$ denote its feature vector. The posterior probability of assigning this query to a candidate device $j$ is modeled as a softmax over the negative squared Euclidean distances between the query feature and all device prototypes
\begin{equation}
    p(y=j\mid\tilde{\mathbf{z}}_{c,t}) = \frac{e^{-d(\tilde{\mathbf{z}}_{c,t}, \boldsymbol{\mu}_j)}}{\sum_{\ell=1}^{C} e^{-d(\tilde{\mathbf{z}}_{c,t}, \boldsymbol{\mu}_\ell)}},
    \label{eq:proto_softmax}
\end{equation}
where $d(\cdot, \cdot)$ denotes the squared Euclidean distance.
Intuitively, each query feature is compared against all device prototypes, and the encoder is penalized when a query is closer to an incorrect device prototype than to its own.
The prototypical loss is then defined as the average negative log-likelihood of the correct device label over all query samples
\begin{equation}
    \mathcal{L}_{\mathrm{proto}} = -\frac{1}{C Q} \sum_{c=1}^{C} \sum_{t=1}^{Q} \log p(y=c\mid\tilde{\mathbf{z}}_{c,t}),
    \label{eq:prototypical_loss}
\end{equation}
where $p(y=c\mid\tilde{\mathbf{z}}_{c,t})$ is the probability assigned to the ground-truth device of the query sample.
Minimizing this loss encourages augmented signals from the same device to cluster tightly around a shared prototype, while pushing signals from different devices apart in the feature space.
After fine-tuning converges, the updated encoder parameters are denoted by $\theta^*$.

The prototypical loss shares the same metric-learning philosophy as the contrastive objective in Section~\ref{sec:pretraining}, as both pull similar representations together and push dissimilar ones apart.
The key difference is that ProtoNet exploits device labels to define similarity at the class level, whereas contrastive pre-training relies on augmentation-induced invariance at the instance level as a proxy for device identity.

\subsubsection{Stage 2 RF Fingerprint Registration}

As illustrated in Fig.~\ref{fig:enrollment}(b), once fine-tuning is complete, the encoder $f_{\theta^*}$ computes the registered RF fingerprint for each enrolled device.
Unlike Stage~1, where CIAug is applied to increase training diversity, the registration stage passes the clean enrollment signals $\mathcal{E}$ directly through $f_{\theta^*}$ without augmentation, so that the stored fingerprints faithfully reflect the actual enrollment conditions.
The registered fingerprint of device $c$ is
\begin{equation}
    \boldsymbol{\mu}_c^* = \frac{1}{K} \sum_{k=1}^{K} f_{\theta^*}(\mathbf{r}_{c,k}).
\end{equation}
These stored fingerprints serve as the device templates for the deployment and are used directly for online identification.

\subsection{Distance-Based Identification}

During online operation, incoming signals are identified using the fine-tuned encoder $f_{\theta^*}$ and the stored fingerprints $\{\boldsymbol{\mu}_c^*\}_{c=1}^{C}$.
For an incoming preamble $\mathbf{r}_t$, the encoder extracts its feature vector $\mathbf{z}_t = f_{\theta^*}(\mathbf{r}_t)$, and the predicted transmitter identity is determined by nearest-fingerprint matching as
\begin{equation}
    \hat{y} = \operatorname*{argmin}_{c \in \{1, \dots, C\}} d(\mathbf{z}_t, \boldsymbol{\mu}_c^*).
\end{equation}
This rule applies the same distance metric as the prototypical loss. Online inference requires only one encoder forward pass and $C$ distance evaluations, enabling sub-millisecond per-packet identification as quantified in Section~\ref{sec:complexity_results}.

\section{Experimental Evaluation}\label{sec:experiment}

\subsection{Experimental Setup}

\subsubsection{Prototype Setup}\label{sec:prototype_setup}

\begin{figure}[!t]
    \centering
    \includegraphics[width=0.8\linewidth]{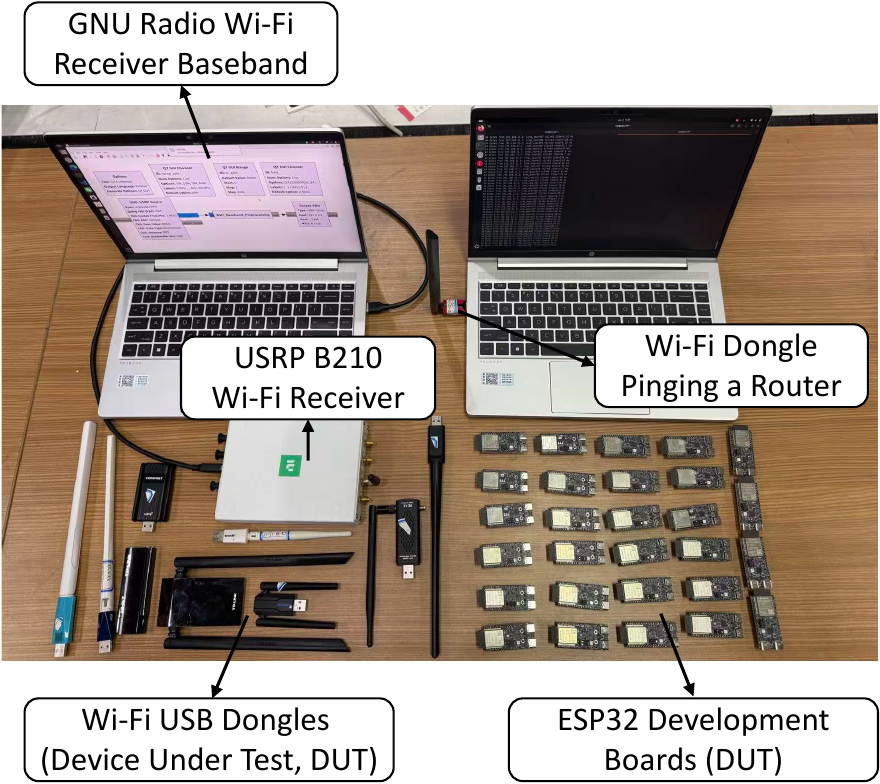}
    \caption{The RFFI prototype uses a USRP B210 SDR as the receiver Rx and a laptop driving various Wi-Fi dongles and ESP32 boards as transmitters Tx.}
    \label{fig:devices}
\end{figure}

As shown in Fig.~\ref{fig:devices}, the prototype uses a USRP B210 SDR as the Wi-Fi receiver and multiple commercial-off-the-shelf (COTS) Wi-Fi USB dongles and ESP32 boards as transmitters. The SDR captures raw I/Q samples and streams them to a host laptop for baseband processing. All transmissions operate on Channel~11 at 2462\,MHz in IEEE 802.11g SISO mode with a 20\,MHz bandwidth. The receiver baseband is implemented in GNU Radio by extending the open-source \textit{gr-wifi} project~\cite{Lin2025GRWiFi} to extract the legacy L-STF and L-LTF preamble for fingerprinting. Because IEEE 802.11n, 802.11ac, 802.11ax, 802.11be, and the upcoming IEEE 802.11bn (Wi-Fi~8) retain this preamble for backward compatibility, the same input representation applies directly to newer Wi-Fi standards.

\subsubsection{Dataset Setup}\label{sec:dataset_setup}

\begin{table}[!t]
    \centering
    \caption{Dataset Description}
    \label{tab:dataset_summary}
    \footnotesize
    \setlength{\tabcolsep}{0pt}
    \renewcommand{\arraystretch}{1.15}
    \begin{tabular*}{\linewidth}{@{\extracolsep{\fill}}lccc@{}}
        \toprule
        \textbf{Dataset} & \textbf{Labels} & \textbf{Role} & \begin{tabular}{@{}c@{}}\textbf{\# of}\\\textbf{Transmitters}\end{tabular} \\
        \midrule
        \textbf{Ambient OTA} & Unlabeled & \begin{tabular}{@{}c@{}}Unsupervised\\Pre-Training\end{tabular} & N/A$^\dagger$ \\
        \midrule
        \textbf{ESP32} & Labeled & \begin{tabular}{@{}c@{}}Supervised\\Pre-Training\end{tabular} & 28 \\
        \midrule
        \textbf{Wi-Fi Dongle} & Labeled & \begin{tabular}{@{}c@{}}Enrollment \&\\Identification\end{tabular} & 10 \\
        \bottomrule
    \end{tabular*}
    \vspace{2pt}
    {\footnotesize\raggedright $^\dagger$ The number of transmitters in the ambient OTA dataset cannot be reliably determined due to MAC randomization.\par}
\end{table}

\begin{figure}[!t]
    \centering
    \includegraphics[width=1\linewidth]{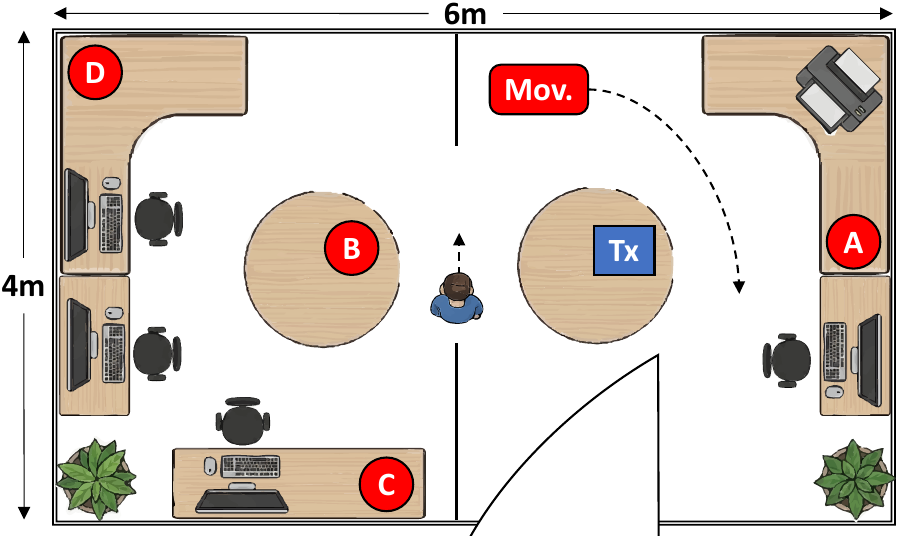}
    \caption{Floor plan of the experimental environment. LocA is the LoS setting, while LocB, LocC, LocD, and Mov.\ introduce human-induced multipath interference, NLoS conditions, long-distance path loss, and receiver mobility.}
    \label{fig:location}
\end{figure}

Table~\ref{tab:dataset_summary} summarizes the three datasets.
\begin{itemize}
    \item \textbf{Ambient OTA.} This dataset contains 93,373 unlabeled packets collected from ambient Wi-Fi transmissions across office buildings, lecture rooms, and public libraries. The receiver scans active channels rather than staying fixed on Channel~11 and records detected packets.
    \item \textbf{ESP32.} This dataset contains labeled packets from 28 ESP32 boards collected in a controlled laboratory. It is used to train the supervised pre-training baseline.
    \item \textbf{Wi-Fi Dongle.} This dataset contains 50,000 labeled packets from 10 COTS Wi-Fi USB dongles collected across five representative indoor scenarios shown in Fig.~\ref{fig:location}, with 1,000 packets per device in each scenario, to evaluate downstream enrollment and identification. LocA serves as the line-of-sight baseline where the transmitter and receiver are placed in close proximity without obstacles. LocB introduces human-induced multipath interference, LocC corresponds to a non-line-of-sight condition with wall obstruction, LocD involves long-distance path loss and reduced SNR, and Mov.\ captures receiver mobility with rapid phase variations and Doppler effects. Each device is enrolled using its first $K$ packets in LocA, whose unobstructed high-SNR conditions provide clean reference signals for learning accurate RF fingerprints. Identification is then evaluated both on the remaining packets in LocA and across the four unseen deployment environments LocB, LocC, LocD, and Mov.
\end{itemize}

\subsubsection{Pre-Training and Enrollment Configuration}\label{sec:config_setup}

All experiments are conducted on a workstation equipped with an Intel Core i5-12600KF CPU and an NVIDIA GeForce RTX~3070 GPU. During pre-training, all models employ the same encoder architecture and Adam optimizer. The supervised baseline is trained on the \textbf{ESP32} dataset and the unsupervised encoder on the \textbf{Ambient OTA} dataset, both with batch size $256$, learning rate annealed from $10^{-3}$ to $10^{-5}$ via cosine scheduling, and early stopping with patience $50$.

During few-shot enrollment, the pre-trained encoder is fine-tuned on the \textbf{Wi-Fi Dongle} dataset with the ProtoNet objective. Unless otherwise specified, the shallow convolutional stage in Block~1 is frozen and the remaining blocks are fine-tuned for $100$ episodes with Adam at learning rate $10^{-3}$. In each episode, CIAug augments the enrollment packets on the fly, producing a support set with $K$ samples per device and a query set with $Q = 10$ samples per device. Each enrollment experiment is repeated for $10$ independent runs, with results reported as the mean and standard deviation across runs.

\subsection{Evaluation of Pre-Training Strategies}\label{sec:pre_train_results}

A central claim of this work is that freely available ambient OTA signals can replace actively collected labeled datasets for encoder pre-training.
To validate this claim, we compare unsupervised pre-training on the Ambient OTA dataset, supervised pre-training on the labeled ESP32 dataset, and random initialization without any pre-training under the same ProtoNet fine-tuning protocol.
Throughout this section, the cross-location mean denotes the average accuracy over the four unseen locations LocB, LocC, LocD, and Mov.

\subsubsection{Identification Performance}

\begin{figure}[!t]
    \centering
    \includegraphics[width=\linewidth]{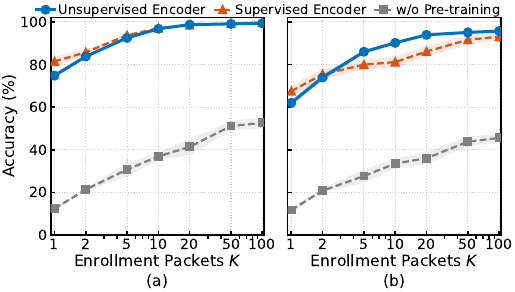}
    \caption{Identification accuracy as a function of the enrollment budget $K$ using ProtoNet across the three encoders in (a) the enrollment setting LocA and (b) the four unseen deployment locations.}
    \label{fig:k_shot_source}
\end{figure}

Encoder pre-training is indispensable across the entire range of enrollment budgets $K$ from $1$ to $100$, with the unsupervised Ambient OTA encoder matching the supervised ESP32 baseline in LocA once $K \ge 10$ and substantially outperforming it across unseen locations once $K \ge 5$ in Fig.~\ref{fig:k_shot_source}.
Without pre-training, ProtoNet starts at $12.36\%$ in LocA and $11.75\%$ across unseen locations at $K=1$ and remains below $53\%$ in both settings even at $K=100$, confirming that episodic prototype matching alone cannot learn generalizable RF features from scratch on a small support set.
At $K=1$, the supervised baseline holds an initial lead of $81.41\%$ versus $74.80\%$ in LocA and $67.48\%$ versus $62.03\%$ across unseen locations because supervised pre-training explicitly separates device classes during representation learning.
As a few additional enrollment packets calibrate the feature space, the unsupervised encoder rapidly closes the gap in LocA, reaching $92.48\%$ at $K=5$, matching the supervised baseline at $K=10$ with $96.74\%$ versus $97.01\%$, and reaching $98.70\%$ at $K=20$.
Across the four unseen locations in Fig.~\ref{fig:k_shot_source}(b), unsupervised pre-training surpasses the supervised baseline once $K \ge 5$, reaching $85.96\%$ versus $79.94\%$ at $K=5$.
The margin expands to $9.03$ percentage points at $K=10$, with $90.16\%$ versus $81.13\%$, and remains consistent through $K=100$ at $95.69\%$ versus $93.04\%$.

\subsubsection{Robustness to Noise}

\begin{figure}[!t]
    \centering
    \includegraphics[width=0.9\linewidth]{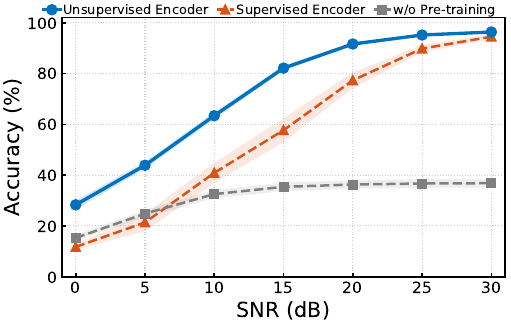}
    \caption{Identification accuracy under varying SNR conditions using ProtoNet with $K=10$. Unsupervised pre-training achieves accuracy comparable to the supervised baseline at high SNR and provides larger gains as SNR decreases.}
    \label{fig:snr_robustness}
\end{figure}

Pre-training consistently improves identification accuracy when AWGN is injected into the test signals in LocA at $K=10$ across the $0$\,dB to $30$\,dB SNR range in Fig.~\ref{fig:snr_robustness}.
At high SNR, the unsupervised encoder achieves accuracy comparable to the supervised baseline, and both pre-trained encoders clearly outperform the randomly initialized one.
As SNR decreases, the advantage of unsupervised pre-training becomes more pronounced.
At $20$\,dB, the unsupervised encoder reaches $91.62\%$ accuracy, versus $77.32\%$ for the supervised baseline.
At $15$\,dB, the gap widens to $24.43$ percentage points with $82.13\%$ versus $57.70\%$.

This robustness gain stems from pre-training data diversity.
The Ambient OTA dataset covers a wider range of transmitters and propagation conditions than the laboratory-collected ESP32 dataset.
Contrastive pre-training on diverse ambient signals encourages the encoder to capture RF characteristics remaining discriminative under changing channel conditions.
In contrast, the supervised baseline benefits from reliable device labels, but its smaller, more homogeneous training set limits generalization under degraded test conditions.

\begin{figure}[!t]
    \subfloat[]{\includegraphics[width=0.48\linewidth]{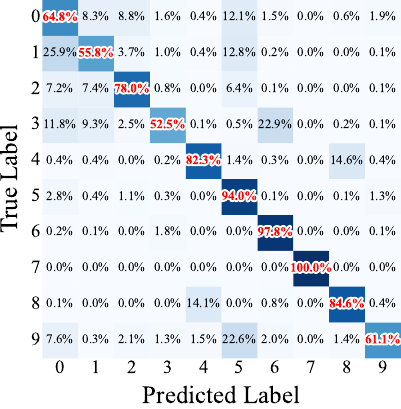}}
    \hspace{0.02\linewidth}
    \subfloat[]{\includegraphics[width=0.48\linewidth]{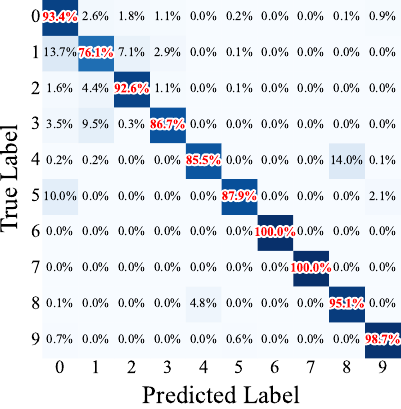}}
    \caption{Confusion matrices at 20\,dB for (a) the supervised pre-trained encoder and (b) the unsupervised pre-trained encoder after fine-tuning.}
    \label{fig:confusion}
\end{figure}
Unsupervised pre-training on the Ambient OTA dataset substantially reduces inter-class confusion among closely spaced transmitters compared with the supervised baseline at 20\,dB, as shown in Fig.~\ref{fig:confusion}.
The supervised encoder remains competitive on device classes with clearer separation, such as classes 6 through 8, but exhibits substantial confusion among less separable classes.
The unsupervised encoder reduces these misclassifications and yields cleaner class boundaries, especially for classes 0 through 2 and class 9.

\subsubsection{Visualization of the Learned Feature Space}

\begin{figure}[!t]
    \subfloat[]{\includegraphics[width=0.5\linewidth]{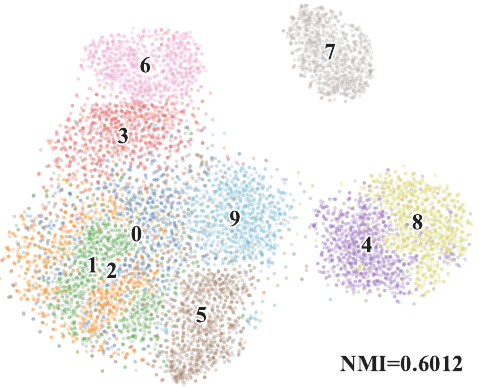}}
    \subfloat[]{\includegraphics[width=0.5\linewidth]{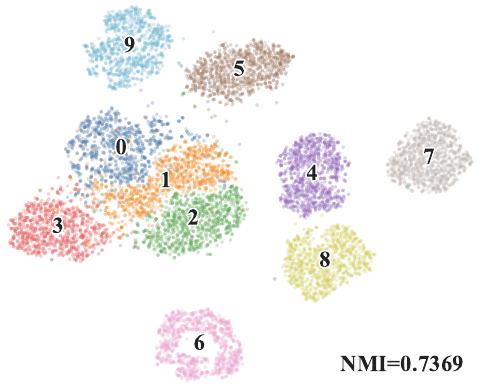}} \\
    \subfloat[]{\includegraphics[width=0.5\linewidth]{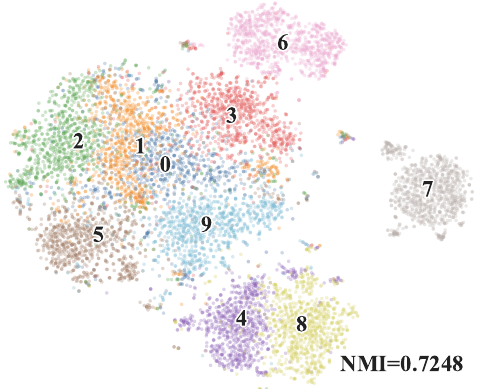}}
    \subfloat[]{\includegraphics[width=0.5\linewidth]{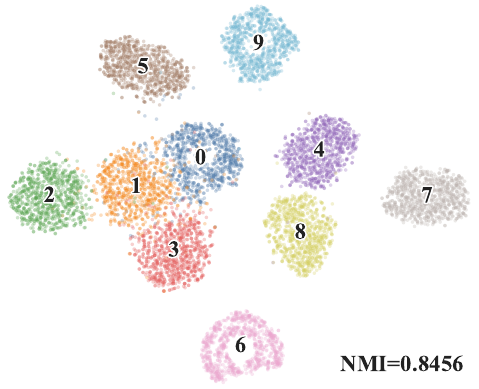}}
    \caption{Feature space and corresponding NMI at 20\,dB for (a) the supervised pre-trained encoder, (b) the unsupervised pre-trained encoder, (c) the supervised pre-trained encoder after ProtoNet fine-tuning, and (d) the unsupervised pre-trained encoder after ProtoNet fine-tuning.}
    \label{fig:feature_space}
\end{figure}

Unsupervised pre-training produces more compact and better separated device clusters than supervised pre-training both before and after ProtoNet fine-tuning, as visualized via t-distributed stochastic neighbor embedding (t-SNE)~\cite{van2008visualizing} in Fig.~\ref{fig:feature_space}.
Clustering quality is quantified by normalized mutual information (NMI) between ground-truth device identities and $k$-means clusters with $k$ equal to the number of devices, where a higher value indicates stronger agreement.
Before fine-tuning, the unsupervised encoder already forms more compact and better separated clusters, achieving an NMI of $0.7369$ compared with $0.6012$ for the supervised encoder.
After ProtoNet fine-tuning, both encoders improve substantially, and the unsupervised encoder maintains a higher NMI of $0.8456$ versus $0.7248$, indicating that the richer pre-training data provides a stronger initialization for downstream fine-tuning.

\subsubsection{Impact of Pre-Training Data Scale and Source}\label{sec:pretrain_scale_ablation}

\begin{figure}[!t]
    \centering
    \includegraphics[width=\linewidth]{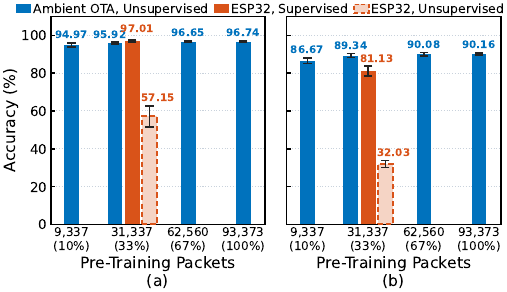}
    \caption{Impact of pre-training data source, objective, and packet scale on identification accuracy at $K=10$ in (a) the enrollment setting LocA and (b) the four unseen deployment locations.}
    \label{fig:pretrain_scale}
\end{figure}

To disentangle the learning objective, data source, and sample scale, Fig.~\ref{fig:pretrain_scale} compares supervised and unsupervised pre-training on the $31{,}337$-packet ESP32 dataset against unsupervised pre-training on Ambient OTA subsets from $10\%$ to $100\%$ ($9{,}337$ to $93{,}373$ packets).
On the ESP32 dataset alone, supervised pre-training reaches $97.01\%$ in LocA and an $81.13\%$ cross-location mean, whereas unsupervised pre-training drops to $57.15\%$ and $32.03\%$.
Because the $28$ ESP32 boards share one hardware model in a single static room, their subtle inter-device differences require explicit identity labels to separate.
Contrastive learning is therefore not intended to outperform supervision on the same labeled set; rather, it unlocks unlabeled ambient OTA signals where MAC randomization precludes supervised pre-training.

Pre-training on diverse ambient signals substantially improves cross-location generalization even under smaller or matched packet budgets.
At the matched $31{,}337$-packet budget, corresponding to $33\%$ of the Ambient OTA dataset, unsupervised pre-training reaches $95.92\%$ in LocA, approaching the $97.01\%$ supervised ESP32 baseline, and achieves an $89.34\%$ cross-location mean that exceeds the baseline by $8.21$ percentage points.
Even the $10\%$ ambient subset ($9{,}337$ packets, less than one-third of the ESP32 dataset) reaches $94.97\%$ in LocA and $86.67\%$ across unseen locations, still surpassing the full supervised baseline in unseen environments.
Scaling further to $67\%$ and $100\%$ saturates at $90.08\%$ and $90.16\%$ across unseen locations as additional packets mostly come from already-observed nearby transmitters, confirming that the gain stems from the hardware and channel diversity of ambient signals rather than packet count.

\subsection{Evaluation of Few-Shot Enrollment}\label{sec:enrollment_results}

\subsubsection{Comparison of Enrollment Schemes}\label{sec:enrollment_schemes}

\begin{figure}[!t]
    \centering
    \includegraphics[width=\linewidth]{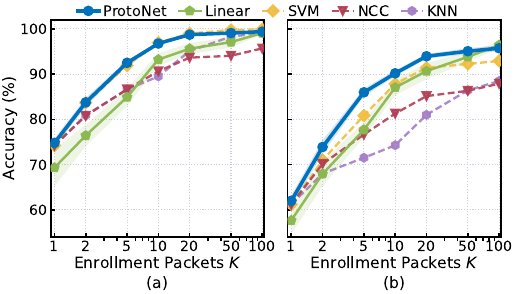}
    \caption{Identification accuracy as a function of the enrollment budget $K$ in (a) the enrollment setting LocA and (b) the four unseen locations, comparing fine-tuned ProtoNet and Linear against frozen-encoder SVM, NCC, and KNN.}
    \label{fig:classifier_k}
\end{figure}

Starting from the same unsupervised Ambient OTA encoder, we compare two categories of enrollment schemes across LocA and the four unseen locations in Fig.~\ref{fig:classifier_k}.
The first category fine-tunes the encoder on the enrollment set for $100$ episodes or epochs with CIAug, comparing ProtoNet against a parametric linear classifier head (Linear).
The second category freezes the pre-trained encoder without Stage~1 adaptation and fits a linear support vector machine (SVM), a nearest-centroid classifier (NCC), or a $1$-nearest neighbor (KNN) classifier to the enrollment features.

As shown in Fig.~\ref{fig:classifier_k}, ProtoNet consistently outperforms both the fine-tuned linear classifier and the frozen-encoder classifiers in the low-shot regime, especially across unseen locations.
At $K=5$ and $K=10$, ProtoNet surpasses Linear by $7.58$ and $3.53$ percentage points in LocA and by $8.26$ and $3.12$ percentage points across unseen locations.
This gap arises because training a randomly initialized linear head from scratch is prone to overfitting with limited enrollment packets, whereas class prototypes are constructed directly from support features.
Meanwhile, the frozen-encoder classifiers remain competitive in LocA but degrade in unseen environments.
At $K=10$, ProtoNet outperforms frozen SVM, NCC, and KNN across unseen locations by $2.32$, $8.88$, and $15.88$ percentage points, since skipping Stage~1 fine-tuning prevents them from using CIAug augmentation to adapt the encoder to channel variations.

\subsubsection{Ablation of Fine-Tuning Strategies}\label{sec:finetune_ablation}

\begin{table}[!t]
    \centering
    \caption{Ablation of ProtoNet Fine-Tuning Strategies in Percent at $K=10$. Freezing All Blocks Reduces to Frozen NCC}
    \label{tab:finetune_ablation}
    \footnotesize
    \setlength{\tabcolsep}{0pt}
    \renewcommand{\arraystretch}{1.15}
    \begin{tabular*}{\linewidth}{@{\extracolsep{\fill}}llccc@{}}
        \toprule
        \textbf{Frozen Blocks} & \textbf{Setting} & \textbf{$\text{lr}=10^{-3}$} & \textbf{$\text{lr}=10^{-4}$} & \textbf{$\text{lr}=10^{-5}$} \\
        \midrule
        \multirow{2}{*}{None}              & LocA  & 95.27\std{0.84} & 92.28\std{0.31} & 91.94\std{0.20} \\
                                           & Cross & 88.97\std{0.88} & 82.89\std{0.53} & 82.19\std{0.20} \\
        \midrule
        \multirow{2}{*}{Block 1}           & LocA  & \textbf{96.74}\std{0.37} & 92.32\std{0.19} & 92.02\std{0.10} \\
                                           & Cross & \textbf{90.16}\std{0.66} & 82.83\std{0.50} & 82.26\std{0.14} \\
        \midrule
        \multirow{2}{*}{Blocks 1 and 2}    & LocA  & 96.41\std{0.25} & 92.60\std{0.12} & 92.10\std{0.10} \\
                                           & Cross & 90.14\std{0.50} & 82.68\std{0.45} & 82.17\std{0.13} \\
        \midrule
        \multirow{2}{*}{All Blocks}        & LocA  & \multicolumn{3}{c}{90.62} \\
                                           & Cross & \multicolumn{3}{c}{81.28} \\
        \bottomrule
    \end{tabular*}
\end{table}

Table~\ref{tab:finetune_ablation} evaluates partial backbone freezing and the learning rate $\text{lr} \in \{10^{-3}, 10^{-4}, 10^{-5}\}$ during Stage~1 ProtoNet fine-tuning at $K=10$.
Freezing Block~1 while fine-tuning Blocks~2 and~3 at $\text{lr}=10^{-3}$ achieves the highest accuracy of $96.74\%$ in LocA and $90.16\%$ across unseen locations.
This setting preserves the low-level waveform representations learned during ambient pre-training while adapting the deeper blocks to the target transmitters.
In comparison, fine-tuning all blocks overfits the $K=10$ enrollment packets per device, reducing accuracy by $1.47$ and $1.19$ percentage points to $95.27\%$ in LocA and $88.97\%$ across unseen locations, whereas freezing Blocks~1 and~2 yields a comparable $96.41\%$ and $90.14\%$.

Conversely, freezing all blocks eliminates Stage~1 adaptation and reduces to frozen NCC, dropping accuracy to $90.62\%$ in LocA and $81.28\%$ across unseen locations.
Across all partial-freezing settings, smaller learning rates of $10^{-4}$ and $10^{-5}$ do not sufficiently adapt the unfrozen blocks within $100$ episodes.

\subsection{Evaluation of the CIAug Module}\label{sec:ablation_main}

\begin{table}[!t]
    \centering
    \caption{Ablation of CIAug Modules in Percent at $K=10$}
    \label{tab:ciaug_ablation}
    \footnotesize
    \setlength{\tabcolsep}{0pt}
    \renewcommand{\arraystretch}{1.15}
    \begin{tabular*}{\linewidth}{@{\extracolsep{\fill}}lccccc@{}}
        \toprule
        \textbf{Configuration} & \textbf{LocA} & \textbf{LocB} & \textbf{LocC} & \textbf{LocD} & \textbf{Mov.} \\
        \midrule
        Full CIAug    & \textbf{96.74}\std{0.37} & \textbf{93.34}\std{0.42} & \textbf{89.11}\std{0.79} & \textbf{86.20}\std{0.99} & \textbf{91.98}\std{0.45} \\
        w/o Multipath & 63.76\std{5.16} & 34.11\std{3.32} & 18.87\std{3.14} & 34.29\std{1.87} & 31.78\std{1.99} \\
        w/o AWGN      & 81.13\std{1.34} & 77.73\std{1.50} & 66.21\std{1.05} & 65.32\std{2.18} & 75.76\std{1.34} \\
        w/o Phase     & 95.02\std{0.79} & 91.46\std{0.84} & 86.86\std{1.49} & 85.60\std{1.00} & 89.43\std{1.09} \\
        w/o CFO       & 96.14\std{0.53} & 92.98\std{0.66} & 86.85\std{1.56} & 85.33\std{0.81} & 91.19\std{0.89} \\
        AWGN-only     & 16.88\std{0.21} & 15.81\std{0.16} & 9.51\std{0.23}  & 7.43\std{0.18}  & 13.30\std{0.16} \\
        \bottomrule
    \end{tabular*}
\end{table}

Table~\ref{tab:ciaug_ablation} reports a leave-one-out ablation of the four CIAug modules across all five indoor scenarios at $K=10$, alongside an AWGN-only baseline.
Synthetic multipath augmentation is the primary driver of cross-location generalization.
Removing the multipath module drops accuracy from $89.11\%$ to $18.87\%$ in LocC and from $91.98\%$ to $31.78\%$ in Mov., while the AWGN-only baseline stays below $17\%$ across all scenarios.
Without multipath randomization, both views of a packet share the ambient channel, letting the encoder overfit to channel characteristics rather than hardware impairments.

Among the remaining modules, AWGN injection provides the next largest gain because the receive SNR varies across locations and distances, and removing it lowers accuracy to $66.21\%$ in LocC and $65.32\%$ in LocD.
Since coarse CFO and phase offsets are already compensated during preamble synchronization, random phase rotation and residual CFO perturbation act as fine-grained regularizers against estimation residuals, further improving accuracy across all five scenarios.

\subsection{Comparison with Self-Supervised RFFI Methods}\label{sec:baseline_comparison}

\begin{figure}[!t]
    \centering
    \includegraphics[width=0.9\linewidth]{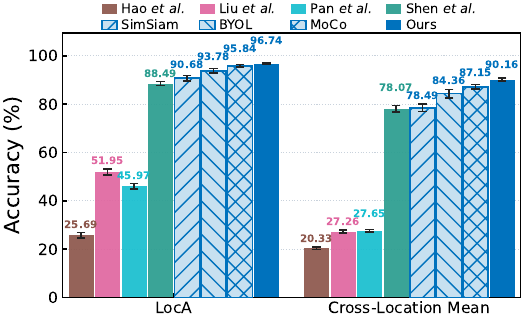}
    \caption{Comparison of recent self-supervised RFFI methods and alternative contrastive objectives paired with CIAug in LocA and across the four unseen deployment locations at $K=10$.}
    \label{fig:baseline_comparison}
\end{figure}

We evaluate two groups of self-supervised baselines under the same $93{,}373$-packet Ambient OTA pre-training and $K=10$ ProtoNet enrollment protocol in Fig.~\ref{fig:baseline_comparison}.
The first group represents three prevailing paradigms in self-supervised RFFI: generic waveform perturbation in Hao \textit{et al.}~\cite{hao2023contrastive} and Liu \textit{et al.}~\cite{liu2023overcoming}, equalization-based preprocessing in Pan \textit{et al.}~\cite{pan2025residual}, and channel-independent learning in Shen \textit{et al.}~\cite{shen2024federated}.
The second group keeps our framework and CIAug module fixed while replacing the NT-Xent pre-training objective with three standard self-supervised algorithms, namely SimSiam~\cite{chen2021exploring}, BYOL~\cite{grill2020bootstrap}, and MoCo~\cite{he2020momentum}.

As shown in Fig.~\ref{fig:baseline_comparison}, our framework reaches $96.74\%$ accuracy in LocA and a $90.16\%$ cross-location mean, outperforming all four literature baselines by at least $8.25$ and $12.09$ percentage points.
Among prior methods, generic waveform perturbations in Hao \textit{et al.}~\cite{hao2023contrastive} and Liu \textit{et al.}~\cite{liu2023overcoming} achieve $25.69\%$ and $51.95\%$ in LocA and drop to $20.33\%$ and $27.26\%$ across unseen locations.
Because neither method emulates multipath propagation, the two augmented views of an ambient packet still share the same environmental channel, causing the encoder to overfit to channel characteristics rather than hardware impairments.
Equalization-based preprocessing in Pan \textit{et al.}~\cite{pan2025residual} reaches $45.97\%$ in LocA and $27.65\%$ across unseen locations, because the L-LTF serves as the channel estimation reference and direct equalization cancels out its signal structure without dedicated compensation.
Channel-independent learning in Shen \textit{et al.}~\cite{shen2024federated} performs best among prior methods at $88.49\%$ in LocA and $78.07\%$ across unseen locations, though its spectrogram-based design is suited to longer transmissions and offers limited frequency resolution on short Wi-Fi preambles.

In the second group, pairing our CIAug pipeline with SimSiam, BYOL, and MoCo yields $90.68\%$, $93.78\%$, and $95.84\%$ in LocA and $78.49\%$, $84.36\%$, and $87.15\%$ across unseen locations, surpassing every literature baseline.
This result confirms that CIAug consistently supports strong cross-location generalization across different self-supervised objectives, while NT-Xent achieves the highest accuracy by exploiting the natural transmitter diversity of ambient signals through in-batch negative pairs.

\subsection{Temporal Stability, Runtime Efficiency, and Scalability}\label{sec:scalability_results}

\subsubsection{Cross-Day Stability and Lightweight Re-Enrollment}\label{sec:cross_day_results}

\begin{table}[!t]
    \centering
    \caption{Cross-Day Accuracy in Percent on $10$ Dongles at $K=10$}
    \label{tab:cross_day}
    \footnotesize
    \setlength{\tabcolsep}{0pt}
    \renewcommand{\arraystretch}{1.15}
    \begin{tabular*}{\linewidth}{@{\extracolsep{\fill}}llcc@{}}
        \toprule
        \textbf{Test Time} & \textbf{Encoder \& Fingerprints} & \begin{tabular}{@{}c@{}}\textbf{Ambient OTA,}\\\textbf{Unsupervised}\end{tabular} & \begin{tabular}{@{}c@{}}\textbf{ESP32,}\\\textbf{Supervised}\end{tabular} \\
        \midrule
        6 Months Later                  & $f_{\text{Apr}}, \{\boldsymbol{\mu}_c^{\text{Apr}}\}$ & \textbf{73.55}\std{0.91} & 71.15\std{2.71} \\
        \midrule
        Oct. Re-Enrollment              & $f_{\text{Oct}}, \{\boldsymbol{\mu}_c^{\text{Oct}}\}$ & \textbf{99.07}\std{0.18} & 97.48\std{0.84} \\
        +1 Week Later                   & $f_{\text{Oct}}, \{\boldsymbol{\mu}_c^{\text{Oct}}\}$ & \textbf{98.14}\std{0.49} & 94.77\std{2.74} \\
        +2 Weeks Later                  & $f_{\text{Oct}}, \{\boldsymbol{\mu}_c^{\text{Oct}}\}$ & \textbf{94.13}\std{1.19} & 90.29\std{2.98} \\
        \bottomrule
    \end{tabular*}
\end{table}

To evaluate temporal stability, Table~\ref{tab:cross_day} tests the $10$ Wi-Fi dongles across three follow-up sessions ($1{,}000$ packets per device): an October session collected six months after the initial April capture, followed by two additional sessions one and two weeks later.
Applying the April encoder $f_{\text{Apr}}$ and fingerprints $\{\boldsymbol{\mu}_c^{\text{Apr}}\}$ directly to the October session without re-enrollment reduces accuracy to $73.55\%$ for the unsupervised encoder and $71.15\%$ for the supervised baseline due to hardware aging and environmental drift.

A lightweight re-enrollment with the first $K=10$ packets per device in the October session yields the updated encoder $f_{\text{Oct}}$ and fingerprints $\{\boldsymbol{\mu}_c^{\text{Oct}}\}$, restoring accuracy on the remaining packets of that session to $99.07\%$ for the unsupervised encoder and $97.48\%$ for the supervised baseline.
Evaluated one and two weeks later on all $1{,}000$ packets per device without any further update, $f_{\text{Oct}}$ and $\{\boldsymbol{\mu}_c^{\text{Oct}}\}$ sustain $98.14\%$ and $94.13\%$ accuracy for the unsupervised encoder, compared with $94.77\%$ and $90.29\%$ for the supervised baseline.

\subsubsection{Runtime Efficiency}\label{sec:complexity_results}

\begin{table}[!t]
    \centering
    \caption{Parameter Count, Storage Footprint, and Latency of Offline Re-Enrollment and Online Identification at $C=10$ and $K=10$}
    \label{tab:complexity}
    \footnotesize
    \setlength{\tabcolsep}{0pt}
    \renewcommand{\arraystretch}{1.15}
    \begin{tabular*}{\linewidth}{@{\extracolsep{\fill}}lrrrr@{}}
        \toprule
        \textbf{Stage} & \textbf{Parameters} & \textbf{Storage} & \textbf{CPU} & \textbf{GPU} \\
        \midrule
        \multicolumn{5}{@{}l}{\textit{Offline Re-Enrollment for $100$ Packets}} \\
        Encoder $f_{\theta^*}$                & 720,384 & 2.75~MB & 27.39~s      & 4.67~s       \\
        \midrule
        \multicolumn{5}{@{}l}{\textit{Online Identification per Packet}} \\
        FFT Preprocessing                     & --      & --      & 29.7~$\mu$s  & 28.8~$\mu$s  \\
        Encoder $f_{\theta^*}$                & 720,384 & 2.75~MB & 677.8~$\mu$s & 269.6~$\mu$s \\
        Fingerprint Matching $\{\boldsymbol{\mu}_c^*\}$ & --      & 10.0~KB & 8.4~$\mu$s   & 22.0~$\mu$s  \\
        \textbf{Total per Packet}             & \textbf{720,384} & \textbf{2.76~MB} & \textbf{715.9~$\mu$s} & \textbf{320.4~$\mu$s} \\
        \bottomrule
    \end{tabular*}
\end{table}

Table~\ref{tab:complexity} summarizes the parameter count, storage footprint, and execution latency of offline re-enrollment and online identification for $C=10$ devices at $K=10$.
The encoder $f_{\theta^*}$ contains $720{,}384$ parameters and occupies $2.75$\,MB, and offline re-enrollment over all $100$ packets completes in $27.39$\,s on the CPU and $4.67$\,s on the GPU.
For online identification, storing the $10$ registered fingerprints $\{\boldsymbol{\mu}_c^*\}$ requires only $10.0$\,KB, and identifying one packet takes $715.9\,\mu\text{s}$ on the CPU and $320.4\,\mu\text{s}$ on the GPU.

\subsubsection{Scalability with Enrolled Device Population}\label{sec:scale_devices_results}

\begin{figure}[!t]
    \centering
    \includegraphics[width=0.95\linewidth]{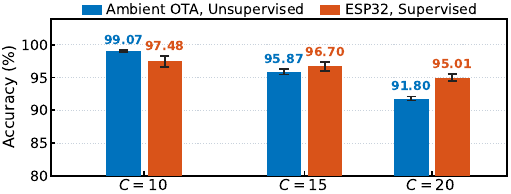}\\[2pt]
    \includegraphics[width=0.95\linewidth]{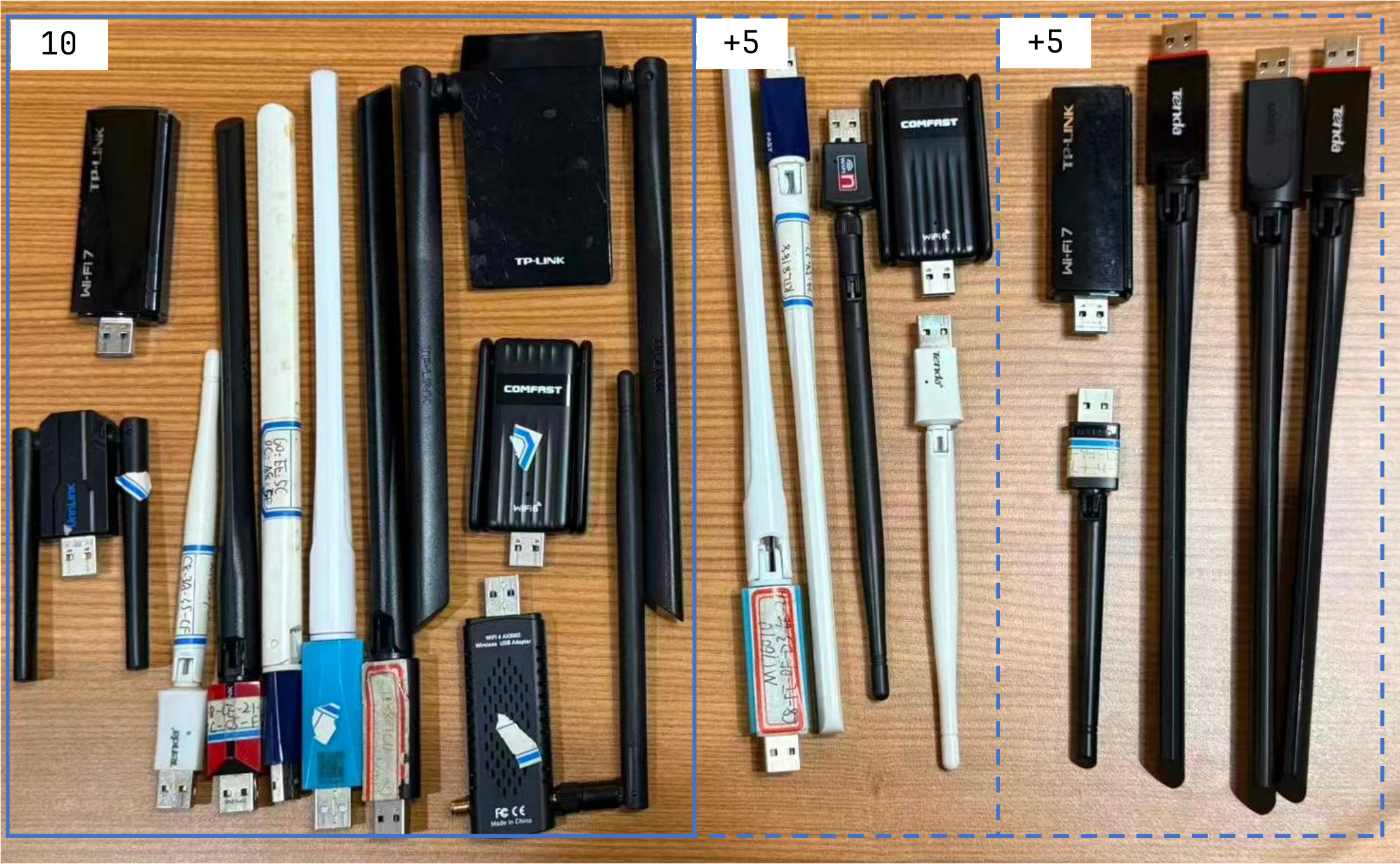}
    \caption{Identification accuracy at $K=10$ across enrolled population sizes $C \in \{10, 15, 20\}$ (top), aligned with the expanded COTS Wi-Fi dongle pool progressing from $10$ to $15$ and $20$ transmitters in increments of five (bottom).}
    \label{fig:large_scale_devices}
\end{figure}

In the October session ($1{,}000$ packets per device), Fig.~\ref{fig:large_scale_devices} evaluates population scalability at $K=10$ as the enrolled pool expands from the original $10$ dongles to $15$ and $20$ COTS transmitters.
Expanding the pool beyond the initial $10$ dongles introduces multiple units of the same hardware model, which narrows inter-device hardware differences.
Because the supervised baseline is explicitly pre-trained with identity labels on $28$ identical ESP32 boards to separate same-model hardware, it exhibits a smaller accuracy drop from $97.48\%$ at $C=10$ to $96.70\%$ at $C=15$ and $95.01\%$ at $C=20$.
Even without pre-training identity labels or dedicated same-model training hardware, the unsupervised Ambient OTA encoder achieves $95.87\%$ at $C=15$ and maintains $91.80\%$ accuracy at $C=20$, remaining within $3.21$ percentage points of the supervised baseline across $20$ COTS devices.

\section{Related Work}\label{sec:related_works}

\textbf{Deep Learning-Based RFFI.}
Deep learning has significantly advanced RFFI by enabling automatic learning of hardware-induced signal features from raw wireless waveforms.
CNNs~\cite{al2020exposing, cai2024toward, han2024data, yu2025frequency}, long short-term memory networks~\cite{roy2019rfal,shen2021radio, al2021deeplora}, and more recent transformer-based architectures~\cite{shen2023toward, ardoin2025tracking, shao2026receiver} have all been applied to RF fingerprint learning.
Compared with handcrafted feature engineering approaches~\cite{xu2015device, wang2016wireless}, these methods provide substantially stronger representation learning capability.
Their performance, however, still relies on large labeled datasets collected from many transmitters under controlled conditions.

This requirement is particularly burdensome in RFFI.
Building a supervised dataset usually requires actively collecting packets from each device, repeating measurements across conditions, and maintaining reliable identity labels throughout the process.
As the number of devices grows, this process becomes costly and difficult to scale.
Many widely used datasets also rely on specialized infrastructure, such as the ORBIT testbed for WiSig~\cite{hanna2022wisig} and an array of $16$ USRP X310 SDRs for ORACLE~\cite{sankhe2019oracle}.
Moreover, controlled laboratory datasets capture only limited deployment diversity and often fail to reflect the multipath dynamics and hardware variability encountered in practice.
For these reasons, the dependence on actively collected and reliably labeled datasets remains a major bottleneck for supervised RFFI.

Recent studies have also examined practical deployment challenges such as edge execution, receiver diversity, and open-set authentication~\cite{jian2021radio,he2020cooperative,xie2021generalizable}.
These settings further underscore the need for representations that generalize beyond a single controlled collection environment.

\textbf{Unsupervised and Few-Shot RFFI.}
Recent work has sought to alleviate the above bottleneck through unsupervised pre-training without identity labels and few-shot adaptation with limited labeled enrollment samples.
The first direction reduces the dependence on labeled data during representation learning, while the second reduces the amount of labeled data required when new devices are admitted into the system.

Several studies have explored unsupervised pre-training for RFFI~\cite{gong2020unsupervised, hao2023contrastive, liu2023overcoming, li2024self, shen2024federated, xiang2025sc3, pan2025residual, song2026green}.
These works demonstrate that contrastive or other unsupervised objectives can learn useful RF representations from unlabeled data.
Their main focus, however, has been to use unsupervised objectives to address representation-level challenges, such as learning features that are less sensitive to wireless channels, receiver diversity, or other domain variations.
The data source itself is usually kept within the conventional active-collection paradigm.
In most cases, the unlabeled data are still collected in controlled laboratory environments with dedicated transmitters, so these methods reduce labeling effort but do not fundamentally remove the burden of dedicated data acquisition.
In particular, they do not exploit ambient over-the-air transmissions as the direct source for RF representation learning.
For downstream adaptation, some methods fine-tune a classifier on a small enrollment set~\cite{shen2024federated, li2024self}, others adopt metric-learning strategies to improve low-shot generalization~\cite{yin2022fewsense, zhao2024cross}, and generative approaches synthesize additional RF samples to augment the training set~\cite{han2024data, zhang2026enhancing}.
While these methods improve adaptation efficiency, they typically assume either a strong encoder pre-trained on controlled source-domain data or additional computational overhead during deployment.

In contrast, the present work pre-trains directly on ambient OTA signals and combines this pre-training stage with a ProtoNet-based enrollment scheme for few-shot downstream deployment.
Rather than relying on unlabeled RF data collected actively in controlled settings, we treat pervasive real-world Wi-Fi transmissions as the pre-training source itself.
This removes dedicated data acquisition, not only identity labeling, from RFFI pre-training, and couples it with few-shot enrollment that generalizes across deployment environments.

\section{Conclusion}\label{sec:conclusion}

This paper presented a data-efficient RFFI framework using freely available ambient OTA Wi-Fi signals.
An unsupervised contrastive learning pipeline trains a general RF encoder on passively harvested ambient transmissions, which are abundant in modern environments but lack reliable device-identity labels due to MAC address randomization.
A domain-specific augmentation module, CIAug, emulates multipath propagation, residual CFO, phase rotation, and noise during both pre-training and enrollment, enabling the encoder to learn channel-robust RF representations.
A ProtoNet-based few-shot enrollment scheme then transforms the general RF feature space into a device-discriminative fingerprint space using only a few labeled packets per device, avoiding the instability of training a parametric classifier from scratch.
Experiments on a real-world prototype with COTS Wi-Fi dongles and a USRP B210 SDR receiver show that, with only ten enrollment packets per device, the framework achieves $96.74\%$ accuracy in the enrollment environment and $90.16\%$ across four unseen locations, outperforming supervised laboratory pre-training under low SNR and channel variations.
A ten-packet-per-device re-enrollment further restores accuracy after six months of hardware and environmental drift.

\bibliographystyle{IEEEtran}
\bibliography{IEEEabrv, ref.bib}

\end{document}